# Suppression of hepatic blood signal for high-resolution multifrequency MR elastography of the liver.

Yanglei Wu[1] MS, Hossein S. Aghamiry[1] PhD, Jakob Schattenfroh[1] MS, Carsten Warmuth[1] PhD, Yikun Wang[1] MS, Lynn Savic[2, 3, 4], Rolf Reiter[1, 5] MD, Jing Guo[1] PhD, Ingolf Sack [1†] PhD

*1. Department of Radiology, Charité – Universitätsmedizin Berlin, Berlin, Germany*

*2. Department of Radiology, Charité – Universitätsmedizin Berlin, Corporate Member of Freie Universität Berlin and Humboldt – Universität zu Berlin, Berlin, Germany*

*3. Experimental and Clinical Research Center (ECRC), A Cooperation of Charité – Universitätsmedizin Berlin and Max Delbrück Center for Molecular Medicine (MDC), Berlin, Germany*

*4. Department of Radiology and Nuclear Medicine, Otto – von – Guericke University Magdeburg, Magdeburg, Germany*

*5. Berlin Institute of Health at Charité – Universitätsmedizin Berlin, BIH Biomedical Innovation Academy, BIH Charité Digital Clinician Scientist Program, Charitéplatz 1, 10117 Berlin, Germany*

*†Corresponding author:*

*Ingolf Sack, Charitéplatz 1, 10117 Berlin / Germany. Fax: +49-30-450-539988. Phone: +49-30-450-539058. E-Mail: ingolf.sack@charite.de*

# Abstract

## Purpose

To improve the anatomical fidelity of liver multifrequency magnetic resonance elastography (MRE) by suppressing blood signals and reducing reconstruction artifacts at vessel–parenchyma interfaces.

## Methods

Potential artifacts in MRE of the liver caused by shear vibrations in major hepatic vessels were investigated using a numerical liver phantom. Fifteen healthy volunteers underwent multifrequency liver MRE with and without blood signal suppression using delay alternating with nutation for tailored excitation (DANTE). Frequency-averaged maps of shear wave speed (SWS) as a proxy of stiffness and loss angle ($\varphi$) of the complex shear modulus were analyzed separately at low (10-25 Hz) and high (30-60 Hz) vibration frequencies. Agreement between acquisitions with and without DANTE preparation was assessed after excluding vessel-affected voxels. The extent of vessel-related artifacts in MRE maps was quantified.

## Results

Simulations demonstrated that blood signal suppression reduces MRE reconstruction artifacts near vessel–parenchyma interfaces. Blood-related SWS errors decreased at all simulated frequencies, with the largest absolute reduction at 10 Hz. In vivo, DANTE-MRE significantly reduced vessel-affected areas by 29.6% at high frequencies and 25.9% at low frequencies. While liver SWS and $\varphi$ remained similar with and without blood suppression at high frequencies, both parameters were approximately 9% lower at low frequencies despite comparable noise levels.

## Conclusion

DANTE-MRE reduces vessel-related reconstruction artifacts and improves the anatomical fidelity of liver MRE parameter maps. The observed reduction in SWS and $\varphi$ at low frequencies further suggests that blood contributes to the apparent tissue viscoelasticity, potentially reflecting frequency-dependent fluid-solid interactions.

**Keywords**

Liver magnetic resonance elastography; DANTE blood signal suppression; wideband imaging; fluid-solid interfaces; anatomical fidelity

# 1 Introduction

Magnetic resonance elastography (MRE) is an established method for detecting and staging liver fibrosis based on viscoelastic tissue properties[1]. MRE estimates tissue mechanical properties by solving an ill-posed inverse problem from measured shear-wave fields[2,3], making the reconstructed maps sensitive to data quality and assumptions underlying inversion[4,5]. Noise and insufficient shear wave penetration can limit the recovery of local mechanical properties and obscure anatomical detail[5,6]. Tissue interfaces introduce additional challenges, particularly near major vessels or fluid cavities and sulci in the brain[7]. This is because turbulent surface waves in the liquid phase cause particle motion to the depth of several wavelengths and therefore lead to a mixture of solid-fluid properties within the interface area. While fluid vibrations due to nearby boundaries or vessel walls can reveal intrinsic properties of the heart[8–10] or aorta[11,12] it has been shown beneficial to suppress signal of fluid vibrations with inversion-recovery (IR) MRE in the brain to better delineate tissue values near fluid-solid boundaries[7]. However, the reported acquisition time of 24 min at a single vibration frequency, together with an approximately 20% reduction in magnitude-image signal-to-noise ratio (SNR), limits the clinical applicability of IR-MRE, particularly in the liver, where lower signal levels and pronounced organ motion pose additional challenges. Additionally, due to long scan times, multifrequency IR-MRE has not yet been possible and the frequency-resolved analysis of fluid-solid interface effects is pending.

For hepatic blood suppression, double inversion recovery (DIR) is a useful approach that has been exploited in single-slice dark-blood quantitative liver imaging[13]. Conventional DIR relies on the inflow of inverted blood into the imaging slice, making blood suppression dependent on flow velocity and direction[14]. Delay alternating with nutation for tailored excitation (DANTE) preparation offers an alternative by suppressing moving-spin signals through a train of low-flip-angle radiofrequency (RF) pulses interspersed with gradients, while largely preserving stationary-tissue magnetization[15]. Direct comparisons in carotid imaging have demonstrated higher dark-blood imaging efficiency with DANTE than with DIR[16]. These features motivated its selection for blood suppression before motion encoding in multi-slice liver MRE.

Recent approaches to multifrequency liver MRE include simultaneous acquisition at 30 and 60 Hz[17–19] and wideband viscoelastic mapping that combines intrinsic motion with externally induced vibrations[20]. Preliminary findings from ultra-wideband liver MRE suggest that frequencies below 20 Hz may be particularly sensitive to inflammation-associated changes in dissipative mechanical properties[21].

In this study, we combined DANTE preparation with wideband multifrequency MRE of the liver[22] to reduce the influence of vascular wave signal on reconstructed tissue properties and improve the anatomical correspondence of mechanical parameter maps. We hypothesized that spurious contributions to mechanical parameters in perivascular regions are more pronounced without blood suppression and contribute to the greater spatial extent of vessel-related effects at low frequencies[22]. To test this hypothesis, we performed numerical simulations and in vivo acquisitions of multifrequency DANTE-MRE and multifrequency MRE without blood suppression in the liver.

# 2 Methods

## 2.1 Numerical simulations

A two-dimensional numerical liver phantom was used to assess whether suppression of spurious vascular wave contributions improves the anatomical correspondence of reconstructed mechanical parameter maps and reduces artifacts across the simulated tissue (Figure 1a, b). The phantom comprised liver parenchyma, vessels with a surrounding wall, a focal lesion, and background tissue on a $902 \times 902$ grid with 0.25-mm spacing. Nominal shear wave speed (SWS) values as proxy of stiffness were 2.0 m/s in liver parenchyma, 3.5 m/s in the vessel wall, 2.5 m/s in the lesion, and 1.5 m/s in the background. A low, nonzero SWS of 0.1 m/s was assigned to the lumen as a phenomenol[8]ogical representation of spurious vascular waves. The nominal vessel-wall thickness was 2.5 mm and the lesion radius was 22 mm.

Time-harmonic wave fields were computed at 11 frequencies from 10 to 60 Hz in 5-Hz increments using a two-dimensional implementation based on the frequency-domain finite-difference modeling framework of Aghamiry et al.[23]. Excitation was provided by 72 synchronized Gaussian sources distributed on a ring of 110-mm radius, with a spatial standard deviation of 2 mm. A 15-grid-point perfectly matched layer surrounded the computational interior. A dimensionless loss-tangent parameter of 0.03 was assigned to all compartments and held constant across frequencies.

At each frequency, the same forward wave field was used to construct input with and without blood suppression. After normalization by the maximum magnitude within the liver, the complex wave field in the lumen was multiplied by 5 without blood suppression and by 0.01 with blood suppression. The larger factor represented a strong spurious vascular contribution without blood-signal suppression; the smaller factor modeled the low vascular magnitude after blood suppression. Phase and the wave field outside the lumen were preserved. Both factors were held constant across frequencies. Thus, both conditions retained the same finite-SWS lumen and mechanical boundary conditions, while differing in the magnitude of the vascular contribution entering reconstruction.

Two wave field components were obtained from the spatial gradients of each amplitude-weighted complex field and processed with wavenumber-based multifrequency dual elasto-visco (k-MDEV) inversion[6], using identical settings for both conditions. Each vibration frequency was reconstructed separately to resolve frequency-dependent effects. The numerical analysis was restricted to SWS. The weighted wave fields were compared at 30 Hz (Figure 2). SWS maps and vessel enlargements were displayed at 30 Hz (Figure 1c-f), together with vessel-crossing profiles at 15, 30, 50, and 60 Hz (Figure 1g, h). Anatomical fidelity was assessed qualitatively by examining the correspondence between reconstructed and prescribed vessel-parenchyma interfaces and identifying spurious SWS variations in tissue compartments that were homogeneous in the prescribed model. Lumen pixels were excluded from the reconstructed maps and profiles in both conditions. All SWS maps used the same color scale and were displayed without additional smoothing.

Quantitative error analysis complemented the assessment of anatomical correspondence and reconstruction artifacts. SWS error was evaluated across the interior liver region of interest (ROI), excluding the lumen and retaining parenchyma, vessel-wall, and focal-lesion pixels. At each frequency, both conditions were evaluated on matched pixels with finite, positive SWS estimates. The normalized root-mean-square error (NRMSE) was calculated as 100 times the Euclidean norm of the reconstructed-minus-prescribed SWS difference divided by the Euclidean norm of the prescribed SWS. Mean signed error was calculated as the mean reconstructed-minus-prescribed SWS difference over the same pixels. Frequency-specific NRMSE and difference in NRMSE between conditions without and with blood suppression (without minus with), expressed in percentage points (%), were used to compare conditions (Figure 3). These deterministic comparisons were descriptive. No inferential statistical tests were applied to the simulated pixels.

## 2.2 DANTE-prepared MRE

A delay alternating with nutation for tailored excitation (DANTE) preparation module was incorporated into a spin-echo based echo-planar imaging MRE sequence to suppress blood signal. DANTE preparation consists of a train of low-flip-angle radiofrequency pulses interleaved with spoiler gradient pulses. Flow-induced phase accumulation during the gradient pulses disrupts the transverse steady state of moving spins, attenuating their signal while largely preserving the longitudinal magnetization of stationary tissue[15].

Within each repetition, the DANTE module preceded fat saturation, motion encoding, and image acquisition (Figure 4). The preparation duration was determined by the number of RF pulses (Np) and the interval between successive pulses (tD), yielding a total duration of Np × tD. The RF pulse duration (Pw) and spoiler gradient pulse duration (Gsw) are illustrated in the enlarged view.

## 2.3 Study participants and MRI acquisition

This study was approved by the institutional review board and local ethics committee and written informed consent was obtained from all participants. All procedures were performed in accordance with the Declaration of Helsinki. Fifteen healthy volunteers (4 female and 11 male participants; mean age, 31.5 ± 7.9 years; range, 22-56 years) were enrolled. None had a known history of liver disease.

All examinations were performed on a 3-T clinical MRI scanner (MAGNETOM Lumina, Siemens Healthineers, Erlangen, Germany) equipped with a 24-channel spine coil and a 12-channel phased-array surface coil. Mechanical vibrations were generated and transmitted to the abdomen by four pressurized-air-powered drivers positioned around the abdomen in a previously described configuration[19]. Eight vibration frequencies were applied: 10, 15, 20, 25, 30, 40, 50 and 60 Hz. At each vibration frequency, mechanical vibration was applied continuously throughout the acquisition, with RF excitation pulses applied in synchrony to the vibration waveform. Wave fields were encoded in three orthogonal directions and sampled at eight uniformly distributed phase offsets. Paired acquisitions were performed with and without DANTE preparation, hereafter referred to as acquisition conditions: with and without dark-blood preparation, respectively. To avoid differences in longitudinal relaxation weighting attributable to TR, the same TR of 2800 ms was used for both conditions, while all other acquisition parameters were kept identical. The acquisition and DANTE preparation parameters are summarized in Table 1.

## 2.4 MRE image processing

Complex MRE data acquired with and without dark-blood preparation were processed independently using the same reconstruction pipeline. Noise Reduction with Distribution Corrected principal component analysis (NORDIC PCA) denoising was applied before inversion[24]. Shear wave speed (SWS in m/s) and loss angle ($\varphi$ in rad) maps were reconstructed using k-MDEV inversion within the standard abdominal processing pipeline deployed on the publicly accessible BIOQIC website (https://bioqic-apps.charite.de)[5,6]. Frequency-averaged SWS and $\varphi$ maps were generated separately for the low-frequency (10-25 Hz) and high-frequency (30-60 Hz) ranges. SWS was used as a surrogate for tissue stiffness, whereas $\varphi$ characterized the relative viscous-to-elastic behavior of tissue[3].

## 2.5 ROI definition and quantitative analysis

Whole-liver regions-of-interest (ROI) were manually delineated on the MRE magnitude images separately for each condition. Vessel-affected regions were identified separately for each frequency range using a normalized histogram-intersection approach. Voxels with finite total displacement amplitudes ⩾4 μm satisfied displacement quality control. For threshold estimation, these voxels were further restricted to those with an in-plane distance >5 mm from the liver boundary.

For each participant and acquisition condition, voxelwise SWS was normalized to the median within this valid interior liver region:

$$R_{s,c,b}(v) = \frac{SWS_{s,c,b}(v)}{median_{u \in \Omega_{s,c,b}}[SWS_{s,c,b}(u)]} \tag{1}$$

where $s$ denotes participant, $c$ denotes condition, $b$ denotes frequency range, $v$ denotes the voxel being normalized, and $u$ indexes voxels within the corresponding valid interior liver region, $\Omega_{s,c,b}$. Probability histograms of dimensionless normalized SWS were constructed with bin edges from 0 to 2.5 in increments of 0.025. Bin counts were divided by the total number of included voxels. Histograms were averaged separately for each condition and frequency range:

$$\bar{p}_{c,b}(j) = \frac{1}{n}\sum_{s=1}^{n} p_{s,c,b}(j) \tag{2}$$

where $p_{s,c,b}(j)$ denotes the probability in histogram bin $j$, and $n$ denotes the number of contributing participants. Each participant received equal weight. The averaged histograms were smoothed using a five-bin Gaussian moving window.

The two averaged histograms were compared over normalized (relative) SWS values of 0.2-1.0. Intersections were identified where, with increasing normalized SWS, the probability without dark-blood preparation changed from higher to lower than that with dark-blood preparation. The intersection was selected according to

$$j_b^* = \underset{j \in \mathcal{J}_b}{\arg\max} \left[ \min_c \bar{p}_{c,b}(j) \right] \tag{3}$$

where $\mathcal{J}_b$ contains the bins immediately preceding the eligible intersections. The common threshold ratio, $r_b$, was then obtained by linear interpolation between the centers of bins $j_b^*$ and $j_b^* + 1$. The ratio was converted to an absolute SWS threshold for each participant and acquisition condition:

$$T_{s,c,b} = r_b median_{u \in \Omega_{s,c,b}}[SWS_{s,c,b}(u)] \tag{4}$$

Valid liver voxels with SWS below the corresponding threshold were classified as vessel-affected. Connected components were identified in three-dimensions using 26-connectivity (face-, edge-, or corner-sharing voxels), and components with volumes smaller than 150 $mm^3$ were removed. The identified regions were visually inspected for each participant, condition, and frequency range.

The relative extent of vessel-affected areas, $f_{s,c,b}$, was calculated by dividing the number of affected voxels by the number of valid voxels within the complete liver ROI and multiplying by 100. Representative vessel-crossing SWS profiles were also extracted.

For agreement analysis, vessel-affected voxels identified from the corresponding SWS maps were excluded from both SWS and $\varphi$ maps. Mean values were calculated across the remaining valid voxels within each liver ROI, excluding nonfinite and nonpositive values. No additional liver-boundary exclusion was applied.

Magnitude SNR was estimated as the ratio of the MRE magnitude signal in liver parenchyma to that in air. Displacement SNR was estimated in decibels (dB) from displacement wave fields within each condition’s whole-liver ROI at each vibration frequency using a wavelet-based blind noise estimation method[7,25].

## 2.6 Statistical analysis

Statistical analyses of the in vivo data were performed using R (version 4.5.1; R Foundation for Statistical Computing, Vienna, Austria). Subject-level mean SWS and $\varphi$ values were summarized as cohort mean ± standard deviation (SD). The relative extent of vessel-affected areas was compared using two-sided paired $t$-tests between conditions within each frequency range and between frequency ranges within each condition. Benjamini-Hochberg correction was applied across these four planned comparisons. At each vibration frequency, displacement SNR was summarized across participants for each condition and compared between conditions using a two-sided paired $t$-test, with Benjamini-Hochberg correction across the eight frequency comparisons. Agreement between conditions was assessed separately for each parameter and frequency range using Bland-Altman analysis. Relative differences were calculated by subtracting the value with DANTE preparation from the value without DANTE preparation, dividing by the mean of the paired values, and expressing the result as a percentage, reporting mean relative difference and 95% limits of agreement (LoA;

difference ± 1.96 SD). Absolute agreement was quantified using the two-way random-effects, absolute-agreement, single-measurement intraclass correlation coefficient, ICC(A,1), with 95% confidence intervals.

# 3 Results

## 3.1 Numerical simulations

Reconstruction with blood suppression showed closer correspondence to the prescribed vessel-parenchyma interfaces and fewer noise-like SWS variations across the reconstructed tissue (Figure 1c-f). Without blood suppression, vessel-related low-SWS regions appeared more spatially extended, and spurious heterogeneity was visible in regions that were homogeneous in the prescribed model. Suppressing the wave field magnitude within the lumen improved the correspondence between the reconstructed and prescribed anatomy and reduced artifacts beyond the immediate vessel boundaries. Vessel-crossing profiles at 30, 50, and 60 Hz also showed fewer local SWS depressions with blood suppression (Figure 1g, h). The quantitative comparison showed lower reconstruction error across the non-lumen liver region. Blood suppression lowered the NRMSE of the reconstructed SWS at all simulated frequencies (Figure 3). The difference in NRMSE between the two conditions was largest at 10 Hz (37.5%) and smallest at 60 Hz (13.5%).

## 3.2 Liver wave fields and SNR

Before denoising, frequency-averaged magnitude SNR was 72 ± 4 with DANTE preparation and 97 ± 8 without DANTE preparation. After denoising, both SNR-values increased to 99 ± 19 and 99 ± 10, respectively (mean ± SD across participants).

Representative liver wave fields at all acquired vibration frequencies are shown in Figure 5A. With DANTE preparation, whole-liver displacement SNR was on average 1.0 dB lower at 10 Hz ($q_{\mathrm{BH}} = 0.029$) but higher by 1.1 dB at 30 Hz ($q_{\mathrm{BH}} = 0.001$) and 0.7 dB at 40 Hz ($q_{\mathrm{BH}} =$ 0.017). Differences at the other five frequencies were not statistically significant after Benjamini-Hochberg correction across the eight frequency-specific comparisons (Figure 5B).

## 3.3 Vessel-related artifact in liver MRE

Across participants, vessel-related spurious low-SWS regions were more extended in the low-frequency range than in the higher-frequency range without dark-blood preparation. DANTE-MRE reduced the spatial extent of artifact in both frequency ranges, as shown in Figure 6A, B. Localized reductions in $\varphi$ were also visible near vessels, broadly corresponding to the low-SWS regions. SWS profiles extracted along the vessel-crossing paths shown in Figure 6C demonstrated narrower regions of reduced SWS with dark-blood preparation in both frequency ranges (Figure 6D).

Across all participants, the relative extent of vessel-affected areas was smaller in DANTE-MRE than without dark-blood preparation in both frequency ranges: 13.2 ± 2.8% versus 17.8 ± 2.5% in the low-frequency range and 7.0 ± 2.9% versus 9.9 ± 3.6% in the high-frequency range (both $q_{\mathrm{BH}} < 0.001$; Table 2 and Figure 6E). Relative to MRE without dark-blood preparation, these differences corresponded to reductions of 25.9% in the low-frequency range and 29.6% in the high-frequency range. Within each acquisition condition, the relative extent of vessel-affected areas was also smaller in the high-frequency range than in the low-frequency range (both $q_{\mathrm{BH}} < 0.001$).

## 3.4 Agreement of liver mechanical parameters between conditions

In the low-frequency range, tissue SWS and $\varphi$ (excluding vessel-affected voxels) were 8.9 ± 7.6% ($p < 0.001$) and 7.0 ± 4.7% ($p < 0.001$) lower with DANTE-MRE compared to standard MRE. The corresponding 95% LoA were −6.1% to 23.9% and −2.2% to 16.2%, respectively. In the high frequency range, no significant difference between MRE with and without DANTE preparation was found (SWS: −0.4 ± 1.8%, $\varphi$: −0.1 ± 3.4%), respectively, with 95% LoA of −4.0% to 3.1% and −6.7% to 6.5%, respectively (Figure 7).

Absolute-agreement ICC(A,1) values were 0.687 (95% CI, −0.019 to 0.907) for SWS and 0.199 (−0.109 to 0.575) for $\varphi$ in the low-frequency range, compared with 0.925 (0.798 to 0.974) and 0.799 (0.495 to 0.928), respectively, in the high-frequency range.

# 4 Discussion

Our study provides insight into vessel-related mechanical artifacts in liver MRE across different excitation frequency ranges and offers a potentially useful approach to improve the anatomical representation of hepatic vessels in MRE maps.

In the numerical phantom, reconstruction with blood suppression improved correspondence at vessel-parenchyma interfaces and reduced noise-like artifacts across the reconstructed tissue. The in vivo maps showed a corresponding reduction in the spatial extent of vessel-related low-SWS regions. Together, these observations support suppression of spurious vascular wave contributions as a means of improving the anatomical correspondence of mechanical parameter maps near vessel-parenchyma interfaces and in the surrounding tissue map.

Spurious vascular contributions can arise because motion encoded within a fluid compartment often reflect guided waves rather than shear-wave propagation. In brain IR-MRE, Lilaj et al. showed that fluid motion driven by adjacent tissue can resemble solid-tissue motion and blur fluid-solid boundaries[7]. They also described apparent softening near interfaces that spreads into neighboring tissue through spatially extended inversion. Suppressing CSF signal improved boundary delineation and reduced these effects[7]. This provides a physical rationale for suppressing hepatic blood signal: motion-related signal from the vascular compartment can otherwise enter the inversion and distort the anatomical representation of vessels and surrounding parenchyma. Similar to Lilaj et al., who investigated CSF suppression in the brain at a vibration frequency of 30 Hz, we observed no significant reduction in MRE-derived tissue parameters following hepatic blood suppression at higher frequencies (30-60 Hz). However, at lower frequencies (10-25 Hz), DANTE-MRE values were approximately 9% below standard MRE tissue values. This difference is unlikely to result from SNR effects, as both conditions showed comparable magnitude SNR after denoising and displacement SNR (see Figure 5). A possible explanation for the lower viscoelasticity values below 30 Hz relates to the effective-medium properties of hepatic tissue. In the living human liver, blood accounts for approximately 25-30% of the total organ volume[26]. If, at low frequencies, part of this blood volume supports wave fields that propagate independently of the solid matrix, its partial or complete signal suppression could alter the apparent wavelengths and wave phases used for MRE reconstruction[27]. Poroelastic wave models incorporated into MRE inversions suggest that fluids contribute to the apparent stiffening of biphasic media, with a more pronounced effect at lower frequencies[28–30]. Ex vivo, blood-containing livers were shown to be stiffer than perfused livers from which blood had been removed prior to excision[31]. Although this model differs from in vivo blood signal suppression using DANTE-MRE, it highlights the contribution of the blood compartment to the effective-medium mechanical properties of liver tissue.

Our numerical model was designed to reproduce spurious vascular contribution of the fluid wave field and its different visibility in the two conditions. The low lumen SWS introduced a wave-like vascular component, while magnitude scaling represented its strong contribution without blood suppression and attenuation with blood suppression. Spatial processing and inversion combine information over neighboring locations and are sensitive to tissue boundaries[3]. A strong vascular component can therefore influence reconstructed SWS outside the lumen, producing both apparent vessel broadening and irregular variations in otherwise uniform tissue. The reduction of these effects after suppression of the lumen wave field magnitude explains why the benefit extends beyond the lumen pixels themselves. Both numerical conditions used the same lumen exclusion after reconstruction, so this improvement was not produced by displaying a different lumen mask.

We interpret the spurious enlargement of vessels at low frequencies as a possible consequence of high-amplitude luminal waves. In a frequency range where wall motions induce a high degree of turbulences and waveguide effects, perivascular areas in the liver reflect a mixture of solid-fluid properties similar to what has been shown in cerebral ventricles across wideband MRE frequencies[32]. Reducing the lumen wave field magnitude through blood suppression limits this influence, improving anatomical correspondence at vessel-parenchyma interfaces and homogeneity of the surrounding tissue map. This interpretation is consistent with the largest absolute numerical error reduction at low frequencies, together with the observed reduction in the relative extent of vessel-affected areas in this frequency range. The numerical error and the relative extent of vessel-affected area in vivo describe complementary outcomes while their effect sizes are not directly comparable.

Reducing the spatial extent of vessel-related effects in surrounding tissue may be particularly beneficial for assessing focal liver lesions adjacent to major hepatic vessels, where vascular artifacts could obscure lesion boundaries or influence measurements within the lesion and surrounding parenchyma[33]. Our findings also have potential implications for low-frequency liver MRE, which has shown promise for detecting inflammation-associated changes in dissipative mechanical properties below 20 Hz[21]. Previous wideband MRE indicated a greater influence of fluid-filled structures on reconstructed parameters at lower vibration frequencies[22], consistent with the greater relative extent of vessel-affected areas observed in the low-frequency range under both conditions in the present study. Dark-blood preparation may therefore facilitate the use of low-frequency liver MRE by reducing vessel-related interference.

This study has several limitations. First, only 15 healthy volunteers were included, and the benefits of DANTE-MRE in patients with liver disease, particularly those with focal lesions adjacent to major hepatic vessels, remain to be evaluated. Second, DANTE preparation reduces tissue signal and may increase acquisition time. Acquisition time was approximately 37% longer than for the MRE protocol without dark-blood preparation using the shortest achievable TR, although both conditions in the present study used identical TRs and acquisition times. NORDIC PCA denoising[24] supported imaging at the spatial resolution used here, but the reduced SNR may constrain further increases in spatial resolution or other SNR-demanding acquisition changes at 3 T. Third, the numerical experiment used a two-dimensional phantom. The low lumen SWS and magnitude factors were selected to mimic spurious vascular waves and their suppression, without calibration to measured blood mechanics or DANTE signal attenuation. Blood flow, the DANTE pulse train, and MR signal formation were not simulated, and loss angle was not evaluated numerically. Finally, vessel-affected voxels were identified from the SWS maps and excluded separately for each acquisition condition. Agreement therefore pertains to the tissue retained under each condition.

In summary, DANTE-MRE improved the anatomical correspondence of mechanical parameter maps and reduced vessel-related reconstruction artifacts. Numerical simulations showed that suppressing the magnitude of spurious vascular waves can improve SWS maps in the surrounding tissue. In vivo, vessel-related low-SWS regions were narrower, while SWS and $\varphi$ measurements in the retained parenchyma agreed closely between conditions at high frequencies.

# Acknowledgment

Funded by the Deutsche Forschungsgemeinschaft (DFG, German Research Foundation) – FOR5628 grant No. 513752256, CRC1340, GRK2260 BIOQIC, CRC1540 grant No. 460333672, Sa901/33-1 grant No. 540759292 M5.

# Data Availability Statement

The data that support the findings of this study are available from the corresponding author upon reasonable request.

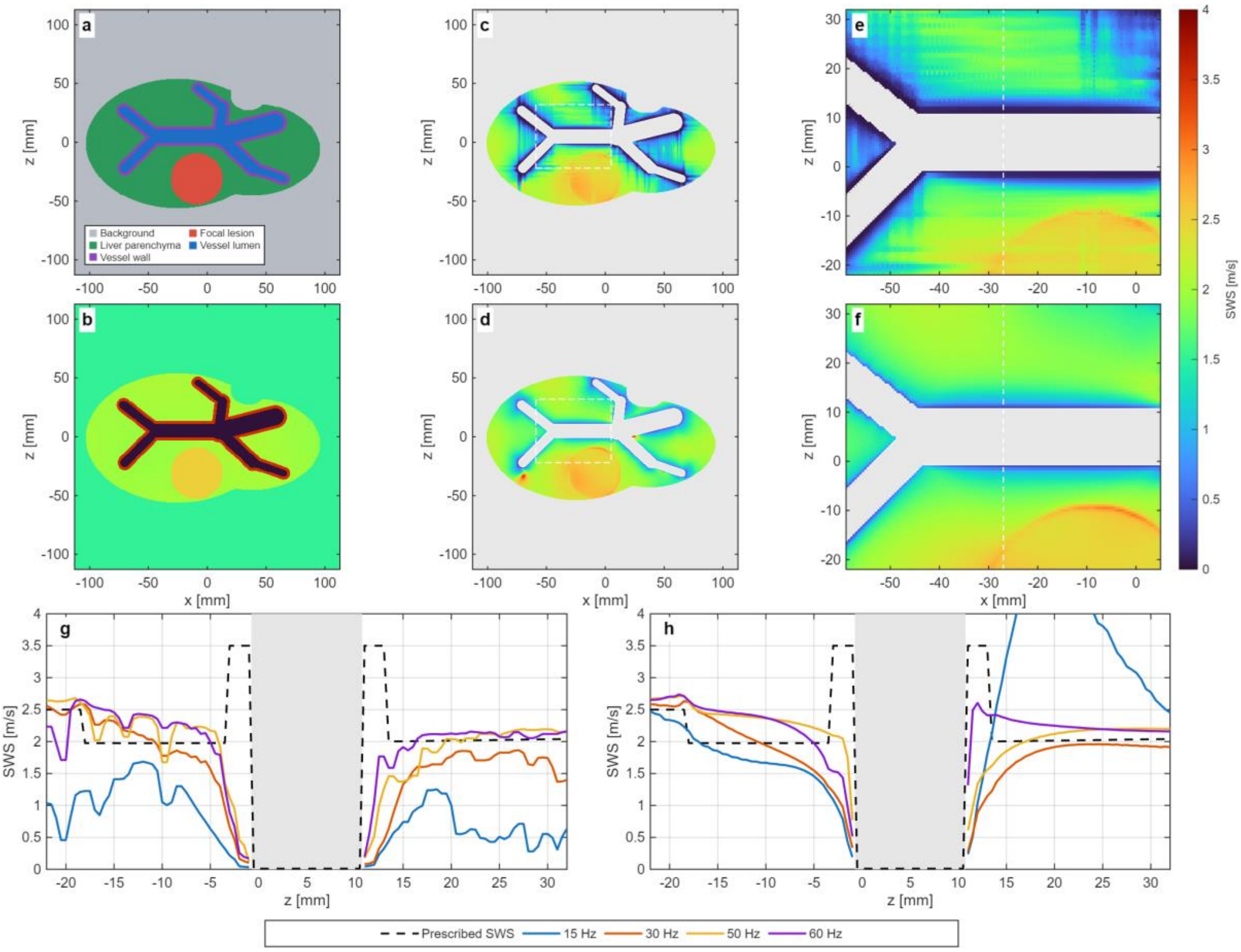

**Figure 1. Numerical liver phantom and reconstructed shear wave speed maps with and without blood suppression.** (a) Phantom compartments and (b) prescribed shear wave speed (SWS) distribution used for both simulations. Nominal SWS values were 1.5 m/s in background tissue, 2.0 m/s in liver parenchyma, 3.5 m/s in the vessel wall, 2.5 m/s in the focal lesion, and 0.1 m/s in the vessel lumen. The low lumen SWS was assigned to mimic spurious vascular waves. (c, d) Reconstructed SWS maps at 30 Hz without and with blood suppression, respectively. The white dashed boxes mark the regions enlarged in (e, f). (g, h) SWS profiles at 15, 30, 50, and 60 Hz without and with blood suppression, respectively, extracted along the white dashed lines at $x = -27$ mm in (e, f). The black dashed curves show the prescribed SWS, and gray shading marks the vessel lumen. Panels (b-f) share the same SWS color scale. Gray regions in (c-f) indicate the excluded lumen or locations outside the interior liver mask.

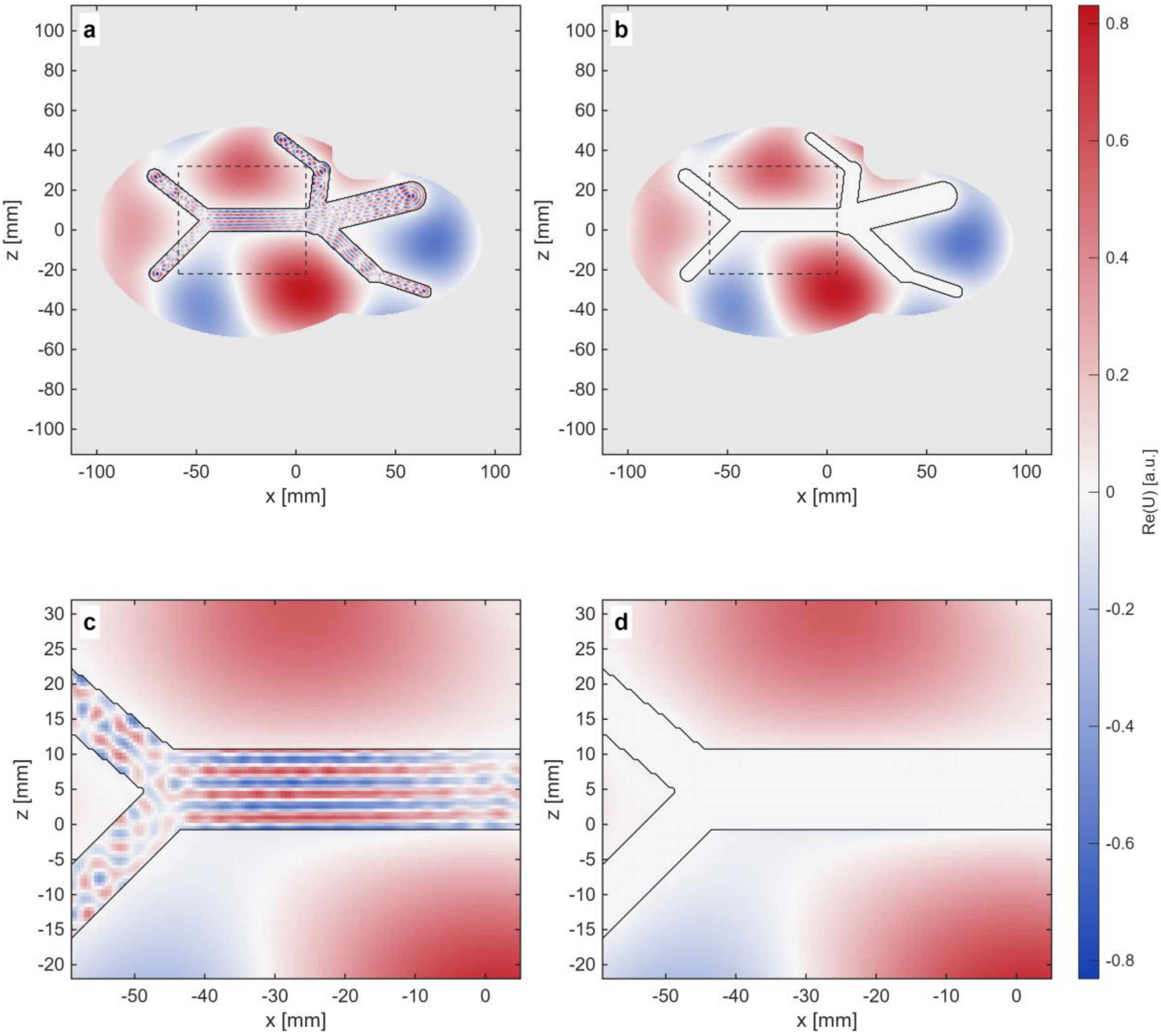

**Figure 2. Modeling spurious vascular waves and blood suppression.** Real parts of the amplitude-weighted complex scalar wave fields at 30 Hz are shown without blood suppression in (a, c) and with blood suppression in (b, d). Panels (a, b) show the full fields; dashed boxes identify the enlargements in (c, d). Black contours indicate the prescribed lumen boundaries.

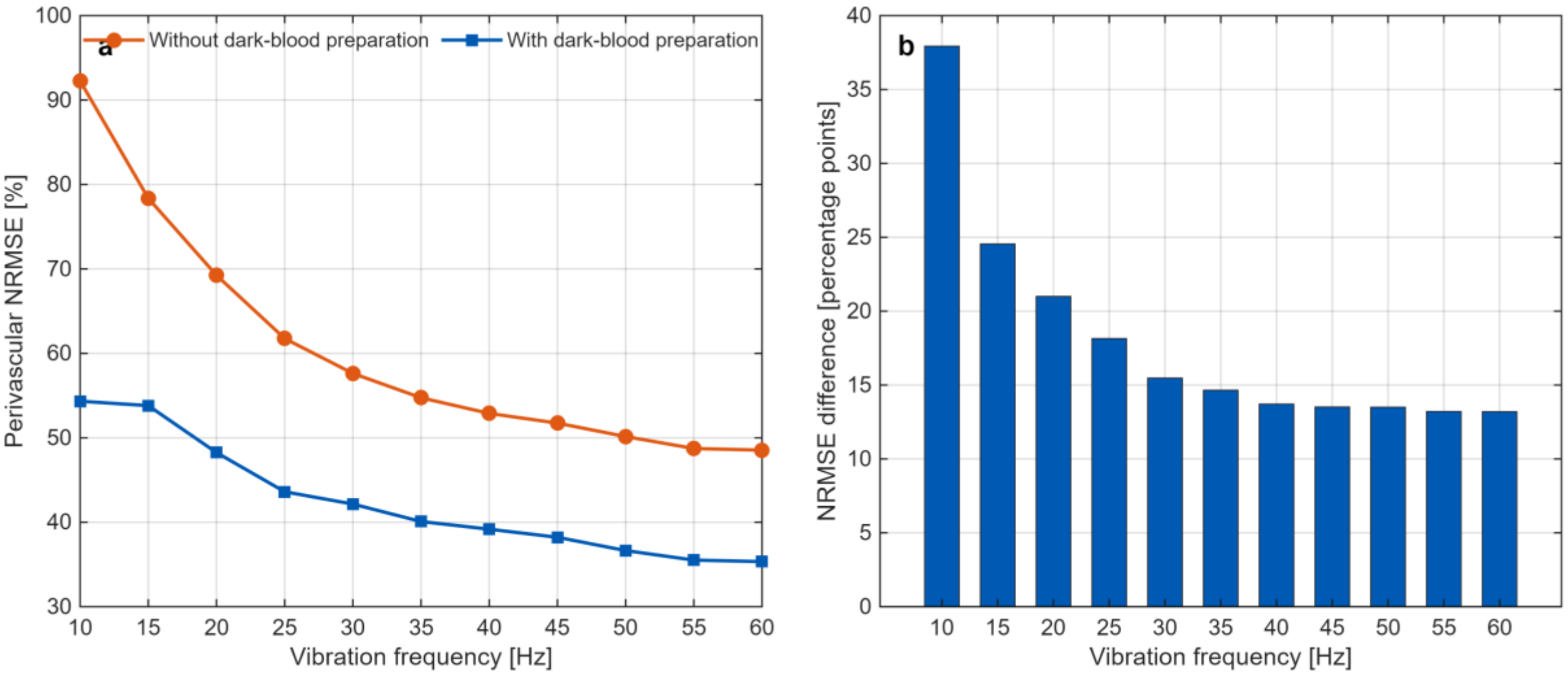

**Figure 3. Frequency-dependent SWS reconstruction error in the non-lumen liver ROI.** (a) NRMSE of SWS relative to the prescribed model for simulations with and without blood suppression. (b) Difference in SWS NRMSE between simulations without and with blood suppression, calculated as NRMSE without suppression minus NRMSE with suppression and expressed in percentage points. Positive values indicate lower error with blood suppression. Errors are evaluated over the interior liver mask, excluding the lumen and retaining parenchyma, vessel-wall, and focal-lesion pixels.

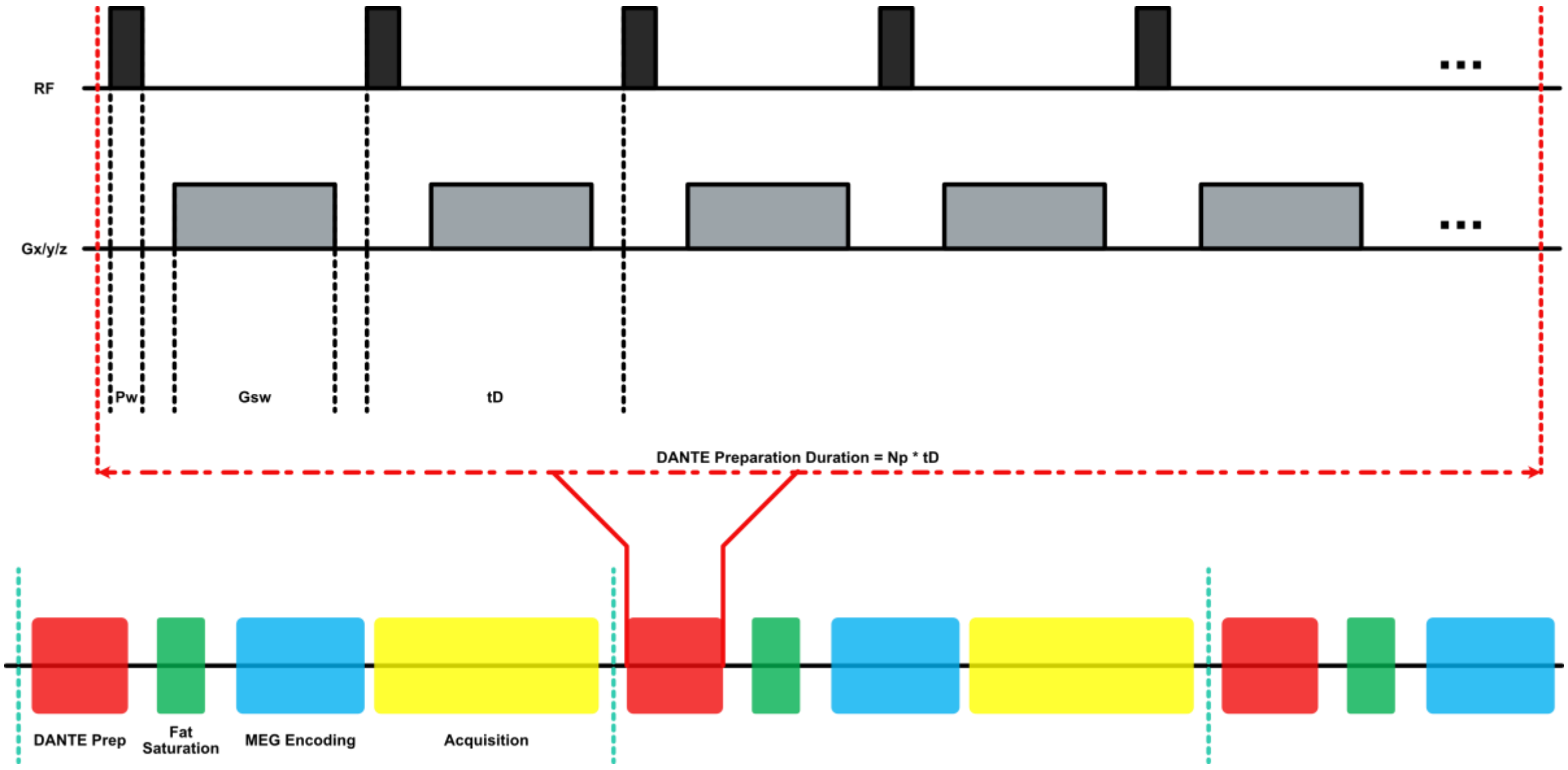

**Figure 4. Pulse sequence schematic of DANTE-prepared MRE.** The DANTE preparation module (red) precedes fat saturation (green), motion-encoding gradients (MEGs; blue), and image acquisition (yellow). The expanded view shows the DANTE train of radiofrequency (RF) pulses interleaved with spoiler gradient pulses. Pw denotes the RF pulse duration, Gsw the spoiler gradient pulse duration, tD the interval between successive RF pulses, and Np the number of RF pulses. The preparation duration is Np × tD.

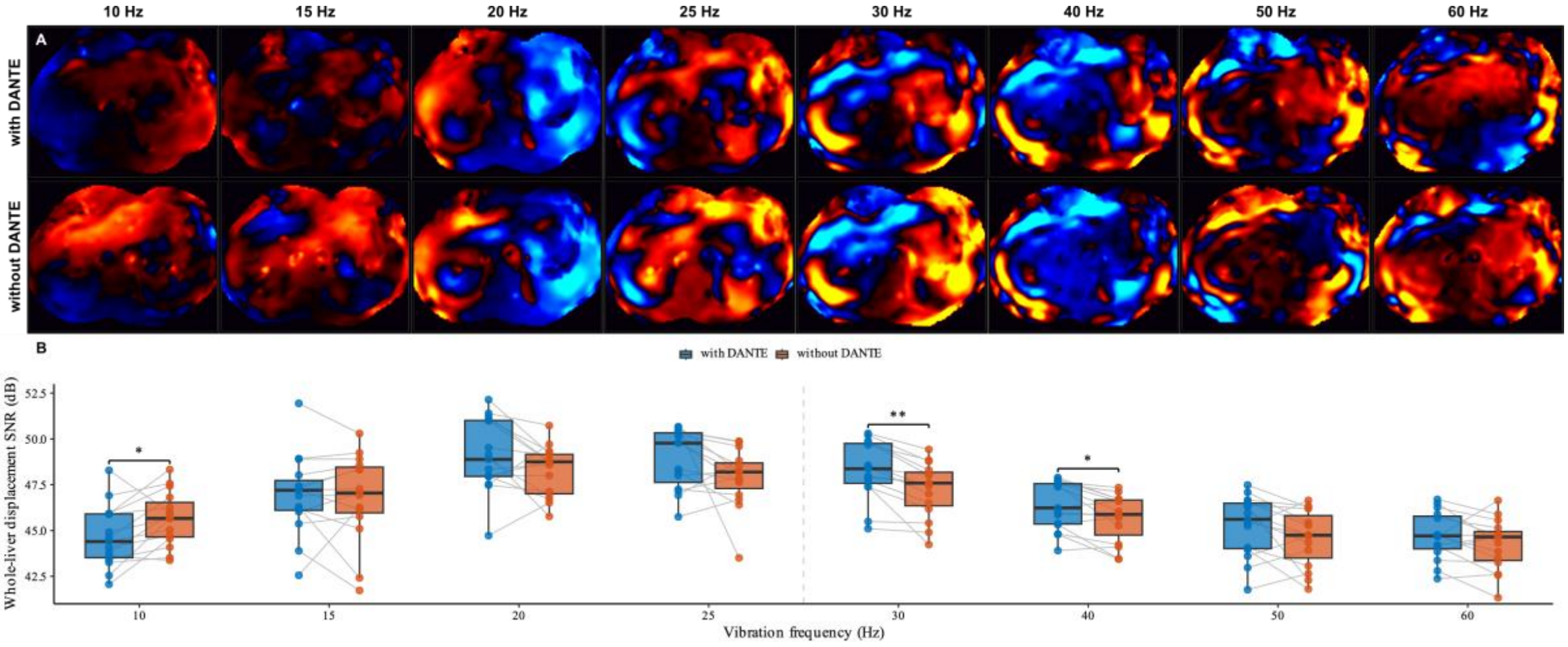

**Figure 5. Liver wave fields and displacement SNR with and without DANTE preparation.** (A) Axial displacement wave fields from one participant. Columns show vibration frequencies of 10, 15, 20, 25, 30, 40, 50, and 60 Hz from left to right. All wave field images are scaled from –100 μm (yellow) to 100 μm (cyan). (B) Paired comparison of whole-liver displacement SNR with and without DANTE preparation at each vibration frequency. Boxes show the median and interquartile range. Whiskers extend to the most extreme observations within 1.5 times the interquartile range of the box edges. Points represent individual participants, and gray lines connect paired measurements. Statistical comparisons used tow paired *t*-tests with Benjamini-Hochberg correction across the eight frequency-specific comparisons. *, $q_{\mathrm{BH}} < 0.05$, **, $q_{\mathrm{BH}} < 0.01$.

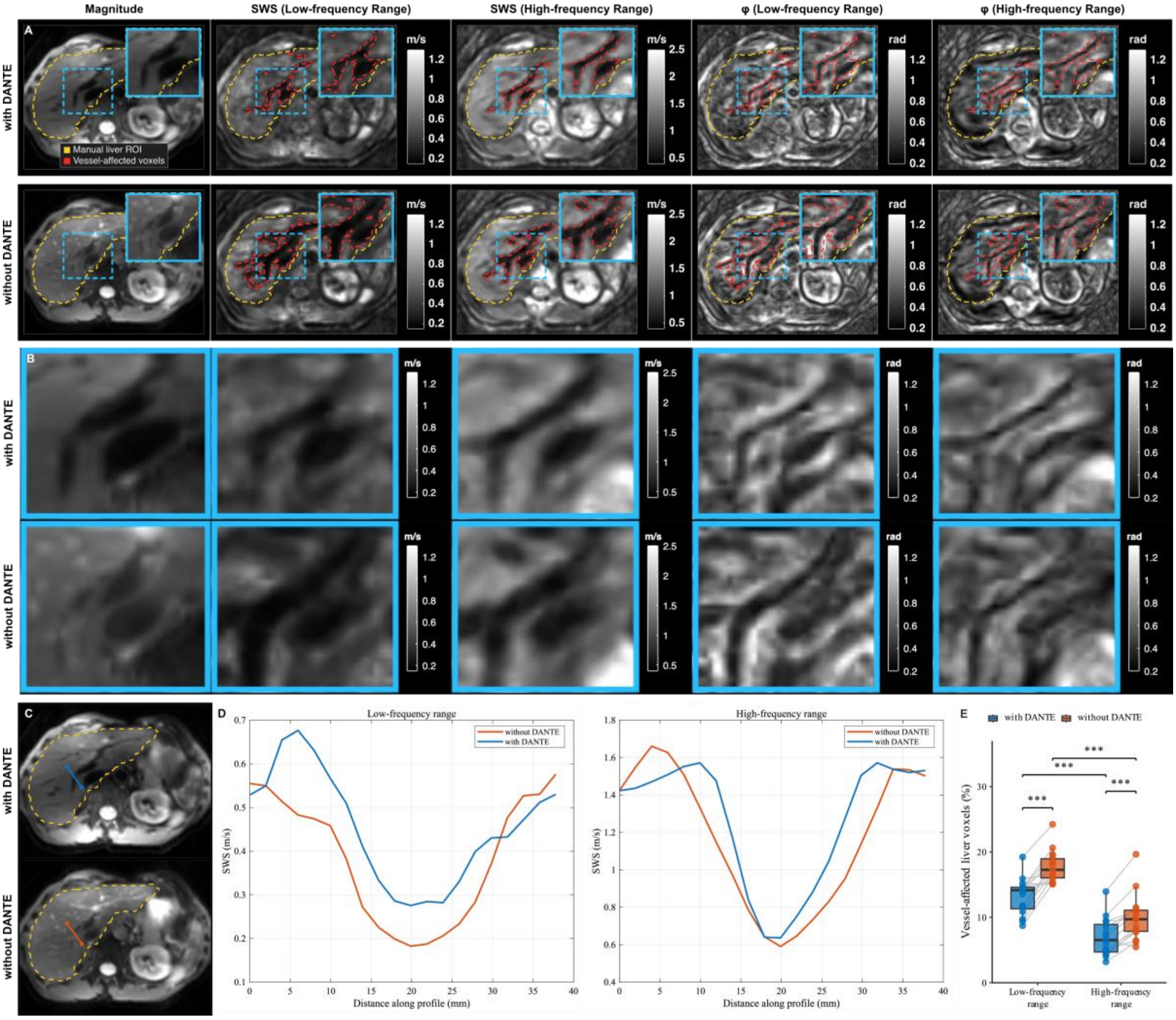

**Figure 6. Comparison of vessel-related effects in liver MRE with and without blood signal suppression (DANTE preparation).** (A) Representative magnitude images, frequency-averaged shear wave speed (SWS) maps, and loss angle ($\varphi$) maps acquired with (top row) and without (bottom row) dark-blood preparation. Columns show, from left to right, magnitude images, SWS maps averaged over the low- and high-frequency ranges, and $\varphi$ maps averaged over the same ranges. The low- and high-frequency ranges are 10–25 Hz and 30–60 Hz, respectively. Yellow dashed contours delineate the manual liver regions of interest; red contours indicate vessel-affected voxels identified from the corresponding frequency-averaged SWS maps. Cyan boxes mark the enlarged regions. (B) Enlarged views of the regions marked in (A), shown without contour overlays and in the same row and column order. (C) Locations of the vessel-crossing profiles for acquisitions with (blue) and without (orange) dark-blood preparation. (D) Corresponding low- and high-frequency SWS profiles with and without dark-blood preparation. (E) Paired cohort comparison of the relative extent of vessel-affected liver areas with and without dark-blood preparation in both frequency ranges. Points represent individual participants, and gray lines connect paired measurements. Statistical comparisons used two-sided paired *t*-tests between conditions within each frequency range and between frequency ranges within each condition, with Benjamini-Hochberg correction across these four comparisons. ***, $q_{\mathrm{BH}} < 0.001$.

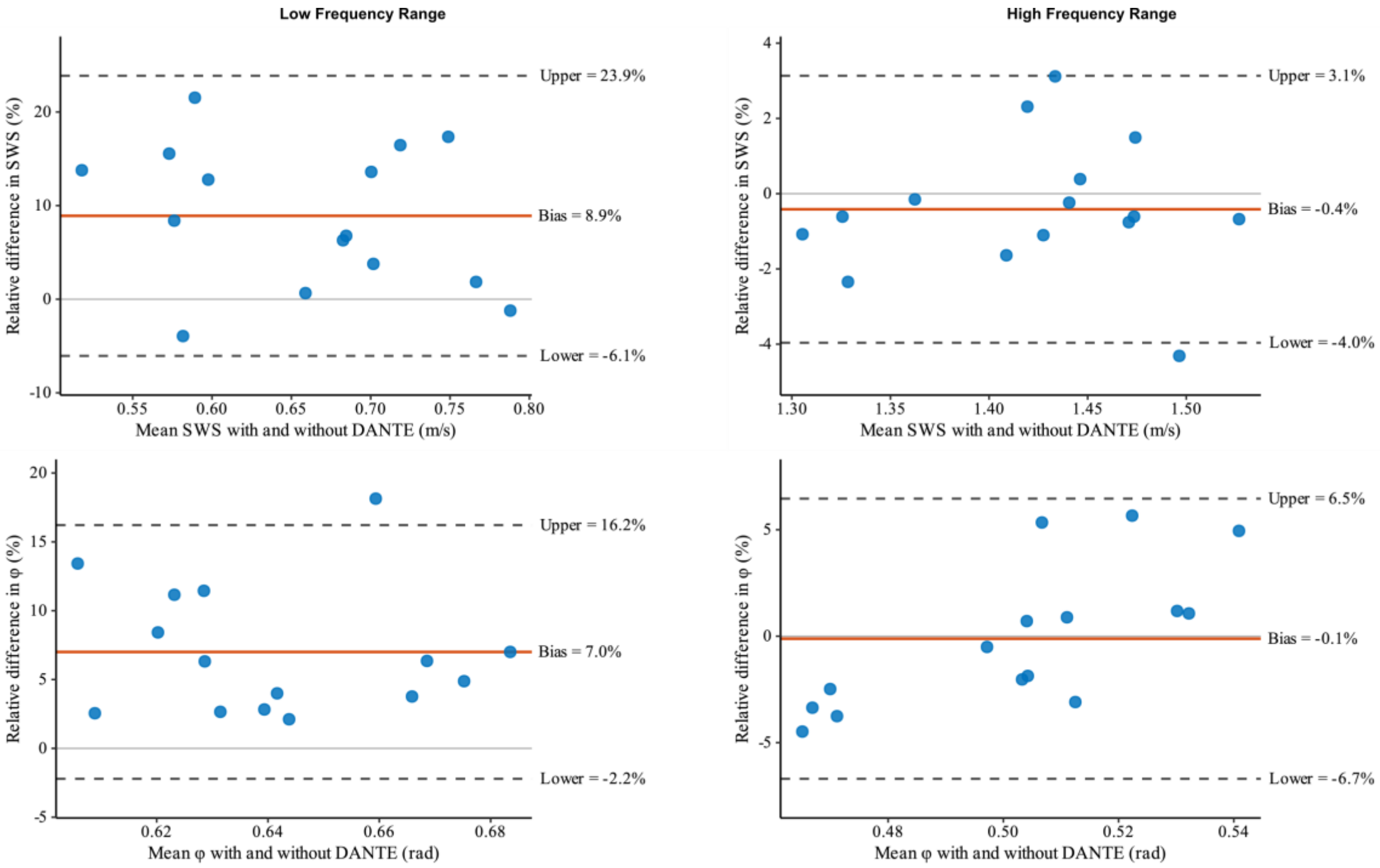

**Figure 7. Agreement of liver MRE measurements with and without DANTE preparation.** Bland-Altman plots comparing shear wave speed (SWS; top row) and loss angle ($\varphi$; bottom row) between acquisitions with and without dark-blood preparation in the low-frequency (10–25 Hz; left column) and high-frequency (30–60 Hz; right column) ranges. Each point represents one participant’s paired mean values within the liver ROI after exclusion of vessel-affected voxels identified from the corresponding frequency-averaged SWS maps. The horizontal axis shows the mean of the two measurements, and the vertical axis shows their relative difference, calculated as 100 × (without – with dark-blood preparation) / paired mean. Solid orange lines indicate the mean relative difference (bias), and dashed gray lines indicate the 95% limits of agreement (bias ± 1.96 standard deviations). Solid gray lines indicate zero difference. Positive values indicate higher measurements without dark-blood preparation.

**Table 1.** MRE acquisition and DANTE preparation parameters

| **Parameter** | **MRE** |
| --- | --- |
| TR (ms) | 2800 |
| TE (ms) | 50 |
| Flip angle (°) | 90 |
| Voxel size ($mm^3$) | 2.5 × 2.5 × 5 |
| Number of slices | 21 |
| Parallel imaging | GRAPPA, factor 2 |
| Partial Fourier | Phase: 7/8 |
| Receiver bandwidth (Hz/pixel) | 1552 |
| Total acquisition time | 9:22 min |
| **Motion-encoding and vibration parameters** | |
| Directions / phase offsets | 3 / 8 |
| MEG amplitude / slew rate | 34 (mT/m) / 100 (mT/m/ms) |
| Vibration frequencies (Hz) | 10, 15, 20, 25, 30, 40, 50, 60 |
| Encoding efficiencies (rad/mm) | 5.70, 12.56, 21.58, 32.31, 44.24, 68.54, 89.39, 102.27 |
| **DANTE preparation** | |
| Np / flip angle (°) | 30 / 18 |
| Pw / tD / Gsw (ms) / Gs (mT/m) | 0.4 / 1.2 / 0.7 / 24 |
| Preparation duration (ms) | 36 |

Encoding efficiencies correspond, in order, to the listed vibration frequencies. MRE, magnetic resonance elastography; DANTE, delay alternating with nutation for tailored excitation; MEG, motion-encoding gradient; Np, number of RF pulses; Pw, RF pulse duration; tD, interval between successive RF pulses; Gsw, spoiler gradient pulse duration; Gs, spoiler gradient amplitude.

**Table 2.** Comparison of liver SWS and $\varphi$ with and without DANTE preparation.

| Mechanical parameter | with/without Dark-Blood | |
| --- | --- | --- |
| | Measurement, mean ± SD | Vessel-affected voxels, % |
| SWS (m/s) Low-frequency range | 0.6±0.1 / 0.7±0.1 | 13.2 / 17.8 |
| $\varphi$ (rad) Low-frequency range | 0.62±0.03 / 0.66±0.03 | |
| SWS (m/s) High-frequency range | 1.4±0.1 / 1.4±0.1 | 7.0 / 9.9 |
| $\varphi$ (rad) High-frequency range | 0.50±0.02 / 0.50±0.03 | |

Values are based on 15 participants with paired acquisitions (30 observations per parameter and frequency range). Measurements are cohort mean ± SD of participant-level ROI means after displacement quality control and condition-specific exclusion of vessel-affected voxels. Paired values are listed with / without DANTE preparation. The relative extent of vessel-affected areas was calculated by dividing the number of excluded voxels by the total number of valid voxels in the whole-liver ROI and multiplying by 100.